\documentclass[lettersize,journal]{IEEEtran}
\usepackage{amsmath,amsfonts}
\usepackage{algorithmic}
\usepackage{algorithm}
\usepackage{array}
\usepackage[caption=false,font=footnotesize]{subfig}
\usepackage{textcomp}
\usepackage{stfloats}
\usepackage{url}
\usepackage{makecell}
\usepackage{verbatim}
\usepackage{graphicx}
\graphicspath{{figures/}}
\usepackage{xcolor}
\usepackage{amsthm}
\newtheorem{theorem}{Theorem}

\newtheorem{definition}{Definition}

\newtheorem{corollary}{Corollary}
\usepackage{bm}
\usepackage{cite}
\usepackage{amssymb}
\begin{document}

\title{Wireless Foundation Model with Low-Rank Masking Strategy}
\author{Wuxia Hu, Caili Guo, \emph{Senior Member, IEEE}, Yang Yang, \emph{Senior Member, IEEE}, \\
Yuanhao Cui, \emph{Member, IEEE}, Dong Wei, and Chunyan Feng, \emph{Senior Member, IEEE}
\thanks{
W. Hu, C. Guo, C. Feng are with the Beijing Key Laboratory of Network System Architecture and Convergence, School of Information and Communication Engineering, Beijing University
of Posts and Telecommunications, Beijing 100876, China (e-mail: wuxiahu@bupt.edu.cn; guocaili@bupt.edu.cn; cyfeng@bupt.edu.cn).

Y. Yang is with the Beijing Laboratory of Advanced Information Networks, School of Information and Communication Engineering, Beijing University of Posts and Telecommunications, Beijing 100876, China (e-mail: yangyang01@bupt.edu.cn).

Y. Cui is with the School of Information and Communication Engineering, Beijing University of Posts and Telecommunications, Beijing 100876, China (e-mail: yuanhao.cui@bupt.edu.cn).

D. Wei is with the Institute of Information Engineering, Chinese Academy of Sciences, Beijing 100085, China (e-mail: weidong@iie.ac.cn).

}
}
\markboth{Journal of \LaTeX\ Class Files,~Vol.~14, No.~8, August~2021}%
{Shell \MakeLowercase{\textit{\textit{\textit{et al}}.}}: A Sample Article Using IEEEtran.cls for IEEE Journals}


\maketitle

\begin{abstract}
Wireless foundation models (WFMs) have demonstrated strong generalization ability across multiple wireless tasks. Existing WFMs typically adopt masked autoencoder (MAE) architectures originally designed for natural images, where random masking is used during pretraining. However, due to characteristics of wireless propagation, the random masking strategy is generally suboptimal for WFMs, since the stable and dominant channel information is mainly concentrated in the low-rank subspace.
To address this limitation, we propose a wireless foundation model with a low-rank masking strategy for WFMs (LoRM-WFM).
Specifically, we first establish a theoretical framework based on the inherent low-rank property of wireless channels, which provides principled guidance for mask locations and ratios. Within the framework, a rank condition is further derived to characterize whether a mask preserves sufficient channel information for reconstruction.
Based on this theoretical framework, a low-rank masking strategy (LoRM) is further developed to guide the pretraining of WFMs.
To enable LoRM, a Gumbel-Sigmoid operator is introduced to generate a continuous soft mask in the forward pass. Besides, a normalized negative log-determinant (Log-Det) loss is employed as a differentiable surrogate for the rank condition.
Experimental results demonstrate that the proposed LoRM-WFM achieves up to 8.12 dB and 7.51 dB reductions in NMSE on the D1--D16 channel reconstruction benchmarks compared with conventional AI systems and existing WFM approaches, respectively.
\end{abstract}


\section{Introduction}
\IEEEPARstart{W}{ith} the rapid evolution of intelligent mobile devices, ubiquitous connectivity and computing have become essential features of next-generation wireless networks \cite{chen2024evolution}. In particular, sixth-generation (6G) radio access networks (RANs) are expected to support reliable and efficient communications between base stations (BSs) and mobile devices in increasingly complex and dynamic environments. To meet the growing demands for high-speed wireless connectivity, large-scale antenna arrays and wideband transmissions lead to high-dimensional channel state information (CSI). Such high-dimensional CSI contains rich information about the wireless propagation environment. However, conventional model-based channel processing techniques often rely on simplified assumptions and accurate channel models, limiting their adaptability to complex and dynamic wireless environments. As a result, data-driven artificial intelligence (AI) techniques have attracted growing attention for intelligent channel processing in RANs \cite{khan2023ai}.

Recent advances in AI have enabled a wide range of applications in RAN, including channel prediction \cite{zhou2024transformer,yang2020deep, mo2025llm4kg}, channel reconstruction \cite{zhang2024sparse, wan2024deep,yang2023ai}, wireless localization\cite{pan2025ai,yang2024positioning,zhu2025vlpsurvey} and so on. 
Unlike conventional model-based approaches that rely on explicit channel models, these methods exploit the strong nonlinear modeling capability of neural networks to learn complex channel distributions directly from data. 
In specific scenarios, task-specific learning-based methods have demonstrated superior performance compared to traditional model-driven techniques \cite{alhammadi2024artificial}. However, such performance gains heavily rely on supervised learning (SL), which requires the collection of large-scale labeled datasets for task-specific training and evaluation. 
In practical wireless systems, it is time-consuming to acquire such labeled datasets. Moreover, the generalization capability of these models is limited, requiring large amounts of labeled data for retraining when the deployment scenario changes \cite{jiang2026comprehensive}. Besides, the need to maintain and store a large number of specific models at the base station (BS) introduces significant complexity in model management and deployment \cite{liu2025wifo}.

The success of foundation models (FMs) in AI has provided new insights into the design of intelligent wireless systems \cite{fontaine2024towards}. Inspired by these advances, wireless foundation models (WFMs) have recently emerged as a promising paradigm.
In general, WFMs refer to large-scale models that are pretrained on large-scale wireless data and can be efficiently adapted to multiple downstream tasks by lightweight task-specific heads \cite{cheraghinia2025foundation}. Specifically, the WFM construction typically consists of two stages, including pretraining and fine-tuning. During the pretraining stage, self-supervised learning (SSL) is employed to learn generic representations from unlabeled wireless data, thereby eliminating the reliance on large amounts of labeled datasets. In the fine-tuning stage, the pretrained model can be adapted to various downstream tasks using only a small amount of labeled wireless data. 
Thus, WFMs offer a promising paradigm for addressing the limitations of conventional SL-based models. 
By deploying WFMs at BS, generic channel representations can be learned from large-scale unlabeled data and efficiently adapted to multiple downstream tasks with minimal labeled data, thereby improving generalization and reducing model management complexity.

Existing WFMs can be categorized into two paradigms \cite{aboulfotouh20256g}. One tends to finetune existing FMs in AI with wireless data \cite{liu2024llm4cp,cui2025exploring,cui2025leveraging,guo2025lvm4csi}, while the other focuses on constructing WFMs through SSL from large volumes of unlabeled wireless data \cite{liu2025wifo,luo2025emind,aboulfotouh20256g}. 
Compared with directly fine-tuning FMs developed in the AI domain, current research efforts tend to build WFMs from scratch in order to capture the unique characteristics of wireless data. 
Most existing WFMs adopt masked autoencoder (MAE)-based architectures to learn representations from channel state information (CSI). For example, Liu \emph{et al.} \cite{liu2025wifo} proposed a WFM for channel prediction, which employs an MAE-based SSL framework to perform large-scale pretraining on spatio-temporal-frequency CSI. 
These studies demonstrate that MAE-based pretraining can effectively learn general wireless representations and achieve promising performance across multiple downstream tasks.

\subsection{Related Works and Challenges}

We first introduce existing studies on WFMs, which can be broadly categorized into two classes, including finetuning large AI models originally developed for other domains and native WFMs specifically designed for wireless signals. Then, we discuss the challenges in the
existing works.

\subsubsection{Finetuning large AI models}

In recent years, extensive efforts have been devoted to adapting large pre-trained AI models to various wireless communication tasks, including channel prediction \cite{liu2024llm4cp,he2026ai_channel_prediction}, channel reconstruction \cite{cui2025exploring, cui2025leveraging}, and wireless localization \cite{guo2025lvm4csi}.
These methods directly leverage wireless datasets to finetune large pre-trained AI models for performing various wireless communication tasks.
For the channel prediction task, Liu \emph{et al.} \cite{liu2024llm4cp} explored the feasibility of finetuning a pre-trained large language model (LLM) for channel prediction by reformulating CSI sequences into tokenized representations that can be processed by the LLM. By supervised finetuning on task-specific datasets collected from different deployment scenarios, the model learns to capture temporal channel evolution patterns and predict future CSI samples. This multimodal design enables the LLM to leverage its strong sequence modeling capability to perform future CSI prediction.
For the channel reconstruction task, Cui \emph{et al.} \cite{cui2025exploring} finetuned a pre-trained GPT-2 model to reconstruct CSI observations by treating the reconstruction problem as a sequence completion task. Furthermore, Cui \emph{et al.} \cite{cui2025leveraging} proposed a mixture-of-agents framework that coordinates multiple LLM-based agents with different reconstruction strategies, enabling the system to adaptively exploit their complementary strengths and improve CR performance in diverse wireless environments.
For wireless localization, Guo \emph{et al.} \cite{guo2025lvm4csi} leveraged the structural similarity between CSI representations and computer vision (CV) data by transforming CSI into image-like formats. Based on this observation, large vision models pre-trained on extensive CV datasets are directly applied as feature extractors for localization tasks, without requiring additional finetuning. The extracted high-level representations are then used to infer user locations through lightweight regression heads.

Although these approaches demonstrate promising performance across multiple scenarios, they are typically designed for a single specific task and lack the flexibility to support multiple wireless tasks within a unified framework. Moreover, large AI models are pretrained on data from AI domains such as natural language or CV, rather than on native wireless signals, which limits their ability to capture the intrinsic structures and physical characteristics of wireless channels \cite{aboulfotouh20256g}. Motivated by these limitations, we next review native WFMs that are pretrained directly on large-scale wireless data.

\subsubsection{Native WFMs}

Direct modeling of wireless modalities to enable multi-task wireless foundation models has recently attracted increasing attention~\cite{alikhani2024large, yang2025wirelessgpt, liu2025wifo, luo2025emind}. These works typically rely on large-scale pretraining over diverse wireless datasets to extract unified representations, which are subsequently adapted to various downstream wireless tasks via fine-tuning.
Sadjad \emph{et al.}~\cite{alikhani2024large} proposed a large wireless model (LWM), which treats CSI as a sequence of patches and adopts a random patch-level masking strategy for self-supervised pretraining using masked channel reconstruction. Besides, Yang \emph{et al.}~\cite{yang2025wirelessgpt} introduced WirelessGPT, which learns universal spatio-temporal-frequency representations through self-supervised pretraining with masked channel token prediction. In addition,  Liu \emph{et al.} \cite{liu2025wifo} proposed a WFM for channel prediction based on an MAE-style self-supervised learning framework, performing large-scale pretraining on spatio-temporal-frequency CSI. Luo \emph{et al.} \cite{luo2025emind} presented the E-Mind architecture, which employs an MAE-based framework to conduct large-scale pretraining over diverse communication signals, including I/Q signals and channel impulse responses (CIR).

Overall, existing WFMs predominantly adopt MAE architectures originally developed for natural images, without fully accounting for the fundamental differences between image data and wireless data. 
In the vision domain, even under high masking ratios, the remaining image patches may still provide useful information for representation learning.
For example, the visible ears or part of the cat face in a heavily masked cat image may still provide useful information to reconstruct the missing parts. 
Recent studies in \cite{sick2025mask,Li2022SemMAE} have further explored semantic masking strategies to preserve informative patches for pretraining. 
However, retaining essential information in wireless signals for mask design remains largely unexplored for CSI. 
In particular, CSI is typically characterized by a few dominant multipath components with low-rank structures.
A high proportion of random masking may discard all critical channel information. 
Consequently, the remaining CSI may fail to learn informative and transferable representations. 
Therefore, an effective masking strategy should preserve
essential channel information while maintaining a
sufficiently challenging pretraining task. Moreover,
channel characteristics vary across propagation
environments, making fixed masking strategies potentially
suboptimal. This motivates the development of adaptive
masking strategies that account for different channel
structures. 
In particular, two key challenges persist for a masking strategy for WFMs.
\begin{itemize}
    \item \textbf{Challenge 1:} How to preserve sufficient channel information for reliable reconstruction under high masking ratios?

    \item \textbf{Challenge 2:} How to design adaptive masking strategies for diverse channel conditions?
\end{itemize}

\vspace{-2mm}
\subsection{Contributions}
The main contribution of this paper is the development of a low-rank masking strategy for WFM (LoRM-WFM), which explicitly incorporates the low-rank structure of wireless channels into a mask-based self-supervised learning framework. To the best of the authors’ knowledge, this is the first work that provides a theoretical foundation for masking design in wireless foundation models and develops a masking strategy guided by low-rank channel theory. The main contributions of this paper are summarized as follows:
\begin{itemize}
    \item We propose LoRM-WFM, which explicitly incorporates the low-rank structure of wireless channels into a mask-based self-supervised learning framework built on MAE architecture. Specifically, a dedicated masking strategy generates channel-aware masks constrained by the low-rank structure. These masks are applied to the complete CSI to construct masked inputs, which are then fed into an encoder-decoder backbone for WFM pretraining.

    \item To address \textit{Challenge 1}, we develop a theoretical framework based on the intrinsic low-rank structure of wireless channels to provide principled guidance for mask design. Specifically, we first introduce the definition of channel-reconstructable masks, which characterizes when a masking pattern preserves sufficient channel information. Based on this definition, we derive a rank condition to characterize whether a mask preserves sufficient channel information for reconstruction. Building upon this condition, we establish a corollary that gives a necessary lower bound on the number of retained observations.
    
    \item To address \textit{Challenge 2}, a low-rank mask strategy (LoRM) is proposed to leverage the above theory to guide the training of WFMs. Specifically, a Gumbel-Sigmoid operator is introduced to generate a continuous soft mask in the forward pass. To enable gradient backpropagation through this non-differentiable hard mask operation, a straight-through estimator (STE) is adopted to allow end-to-end training of the proposed network. Besides, we employ a normalized negative log-determinant (Log-Det) loss as a differentiable surrogate for the rank-preservation condition.
\end{itemize}

We apply the proposed LoRM-WFM to representative channel-related tasks on multiple datasets to demonstrate its effectiveness. Experimental results on three downstream tasks demonstrate that the proposed LoRM-WFM achieves up to 8.12 dB and 7.51 dB reductions in NMSE on the D1--D16 channel reconstruction benchmarks compared with SL-based AI systems and existing WFM approaches, respectively.

The rest of this paper is organized as follows. Section II introduces the typical WFM system model. Section III provides the theoretical framework based on the intrinsic low-rank structure. Section IV presents the proposed LoRM-WFM and the LoRM. The experimental results and analysis are discussed in Section V. Finally, Section VI concludes this paper.

\vspace{-3mm}
\section{System Model}
\label{Systemmodel}
This section considers a typical WFM system based on the MAE architecture for learning representations from CSI. Specifically, a masking module is applied to the full CSI to generate masked observations, which are then fed into the encoder–decoder network for representation learning and reconstruction. Then, the wireless channel model considered in this work is introduced. Finally, we discuss the challenges of the typical WFM systems and the motivations for our proposed system.

\begin{figure}[t!]
\centering
\includegraphics[width= 0.95\linewidth]{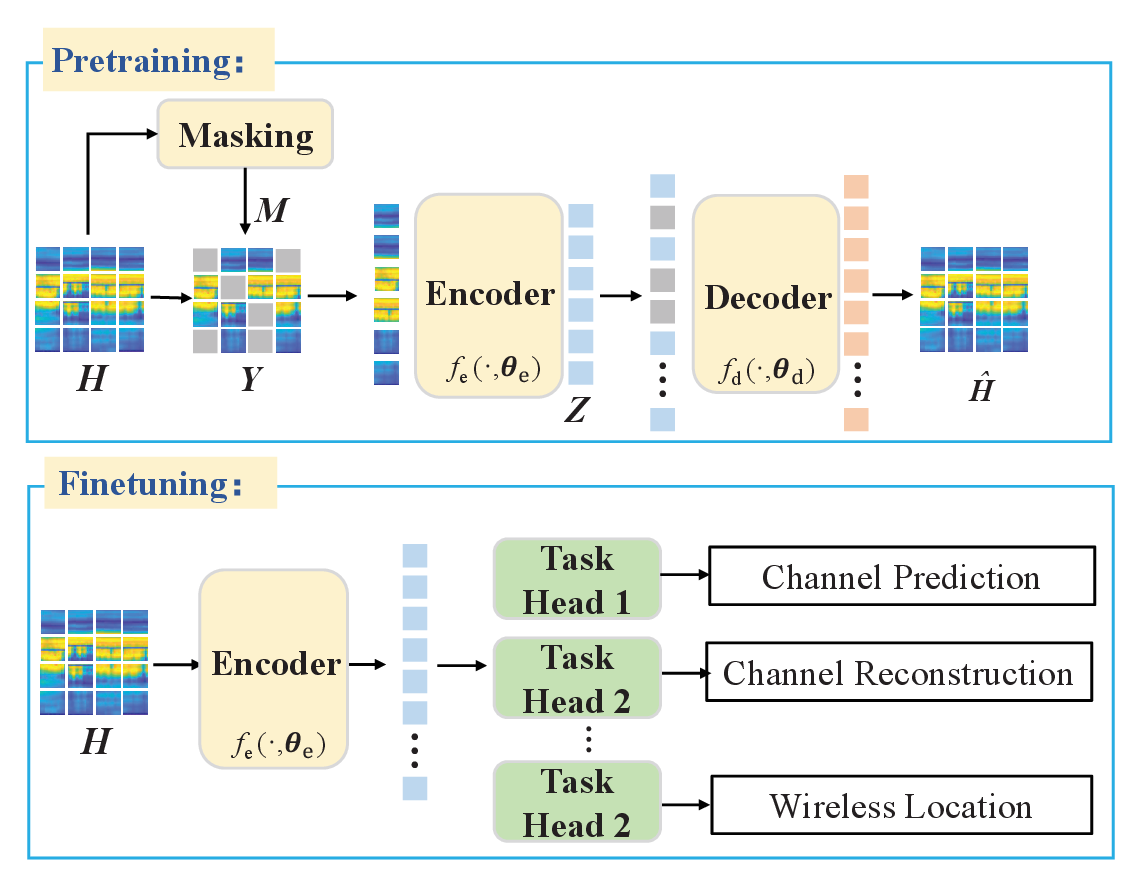}
\caption{Typical WFM pretraining stage with MAE architecture.}
\label{WFM}
\end{figure}

\subsection{System Model}
Fig. \ref{WFM} shows the typical WFM pretraining stage with MAE architecture. In particular, the WFM construction typically consists of two stages, including pretraining and fine-tuning. During the pretraining stage, the WFM consists of a masking module that masks the complete CSI according to a given observation strategy, an encoder backbone that learns a compact latent representation from the masked CSI, and a decoder backbone that reconstructs the missing CSI tokens for self-supervised training. 
After pretraining, the learned channel representation extracted by the encoder is adapted to downstream wireless tasks through lightweight task-specific heads at the fine-tuning stage. Here, we focus on the pretraining stage.

In particular, the input to the pretraining model is the full CSI matrix ${ \bm{H} \in \mathbb{C}^{N_{\mathrm{a}} \times N_{\mathrm{f}}}}$, where ${N_{\mathrm{a}}}$ and ${N_{\mathrm{f}}}$ denoting the antenna-domain and frequency-domain dimensions, respectively. During the pretraining stage, a typical WFM first applies a masking module to the full CSI to generate masked inputs. To characterize the masking operation, a binary mask matrix $\bm{M} \in \{0,1\}^{N_{\mathrm{a}} \times N_{\mathrm{f}}}$ is introduced, which has the same dimension as the complete CSI matrix $\bm{H}$. The mask matrix is used to represent the masking process in the MAE framework, where each mask element takes a value of $1$ if the corresponding channel component is retained, and $0$ if it is masked.

Based on the mask matrix $\bm{M}$, the masking process can be equivalently formulated as an element-wise masking operation given by
\begin{equation}
\bm{Y} = \bm{M} \odot \bm{H},
\label{eq:masking_operation}
\end{equation}
where $\odot$ denotes the Hadamard product. 
Then, the masked CSI matrix $\bm{Y}$ is fed into the WFM encoder to extract a compact latent representation, which can be expressed as
\begin{equation}
\bm{Z} = f_{\mathrm{e}}(\bm{Y}; \boldsymbol{\theta}_{\mathrm{e}}),
\label{eq:encoder}
\end{equation}
where $f_{\mathrm{e}}(\cdot;\boldsymbol{\theta}_{\mathrm{e}})$ denotes the WFM encoder parameterized by $\boldsymbol{\theta}_{\mathrm{e}}$. The encoder aims to learn a compact and structure-aware latent representation from the masked CSI.

Following the encoder, a decoder is employed to reconstruct the masked CSI components for self-supervised pretraining. The reconstruction process is given by
\begin{equation}
\hat{\bm{H}} = f_{\mathrm{d}}(\bm{Z}; \boldsymbol{\theta}_{\mathrm{d}}),
\label{eq:decoder}
\end{equation}
where $f_{\mathrm{d}}(\cdot;\boldsymbol{\theta}_{\mathrm{d}})$ denotes the WFM decoder with parameter set $\boldsymbol{\theta}_{\mathrm{d}}$. 
Accordingly, the objective of the pretraining stage is to minimize the reconstruction error between the reconstructed CSI $\hat{\bm{H}}$ and the original CSI $\bm{H}$ over all CSI entries, which can be formulated as
\begin{equation}
\min_{\boldsymbol{\theta}_{\mathrm{e}},\,\boldsymbol{\theta}_{\mathrm{d}}}
\ \mathcal{L}_{\mathrm{rec}}
=
\left\|
\bm{H}
-
f_{\mathrm{d}}\!\left(
f_{\mathrm{e}}\!\left(
\bm{M} \odot \bm{H};\, \boldsymbol{\theta}_{\mathrm{e}}
\right);\,
\boldsymbol{\theta}_{\mathrm{d}}
\right)
\right\|_{\mathrm{F}}^2,
\label{eq:pretrain_loss}
\end{equation}
where $\|\cdot\|_{\mathrm{F}}$ represents the Frobenius norm. 

\subsection{Channel Model}

We consider a downlink multiple-input single-output orthogonal frequency-division multiplexing (MISO-OFDM) system, where the channel between the BS and the user equipment (UE) is denoted by ${ \bm{H} \in \mathbb{C}^{N_{\mathrm{a}} \times N_{\mathrm{f}}}}$. The BS is equipped with a uniform planar array (UPA), which consists of antenna elements arranged along the horizontal dimension ${N_{\mathrm{h}}}$ and vertical dimension ${N_{\mathrm{v}}}$ with ${N_{\mathrm{a}}}=N_{\mathrm{h}} \times N_{\mathrm{v}}$. Assume the OFDM system has $N_{\mathrm{f}}$ subcarriers, where the subcarrier spacing is denoted by $\Delta f$.

Based on the MISO-OFDM, a conventional geometric channel model with ${L}$ propagation paths is adopted \cite{zhang2024latest}, where the downlink channel is expressed as a superposition of multiple paths.
Specifically, let $\alpha_{l}$ denote the complex gain of the $l$-th path, and the angle of departure (AoD) be characterized by an azimuth angle $\phi_{l}$ and an elevation angle $\theta_{l}$. The corresponding array response vector is denoted by $\bm{a}(\phi_{l},\theta_{l})$. Then, the channel at subcarrier frequency $f$ and time instant $t$ can be written as
\begin{equation}
\bm{h}(t,f)
=
\sum_{l=1}^{L}
\alpha_{l} \, \bm{a}(\phi_{l},\theta_{l})
e^{-\mathrm{j}2\pi f \tau_{l}}
e^{\mathrm{j}2\pi \nu_{l} t},
\label{eq:channel_model}
\end{equation}
where $\tau_{l}$ and $\nu_{l}$ denote the delay and Doppler shift of the $l$-th path, respectively.
Since this work mainly focuses on channel in the spatial-frequency domain, the channel is sampled at a fixed time instant $t_0$ in the subsequent analysis. Accordingly, the channel model in \eqref{eq:channel_model} can be rewritten as
\begin{equation}
\bm{h}(t_0,f)
=
\sum_{l=1}^{L}
\alpha_{l} \, \bm{a}(\phi_{l},\theta_{l})
e^{-\mathrm{j}2\pi f \tau_{l}}
e^{\mathrm{j}2\pi \nu_{l} t_0}.
\label{eq:channel_fixed_time}
\end{equation}

By absorbing the Doppler-induced phase term into the complex path gain, the channel can be equivalently expressed as
\begin{equation}
\bm{h}(t_0,f)
=
\sum_{l=1}^{L}
\tilde{\alpha}_{l} \,
\bm{a}(\phi_{l},\theta_{l})
e^{-\mathrm{j}2\pi f \tau_{l}},
\label{eq:channel_simplified}
\end{equation}
where $\tilde{\alpha}_{l} = \alpha_{l} e^{\mathrm{j}2\pi \nu_{l} t_0}$ denotes the effective complex gain of the $l$-th propagation path at the considered time instant. 
By arranging the above expression into a matrix form, the channel matrix $\bm{H}$ can be obtained.

\subsection{Motivation}
Reliable reconstruction of complete CSI from masked observations is feasible only when both the masking strategy and the representation learning process are properly designed. Specifically, for a given channel realization $\bm{H}$, the masked observation $\bm{M}\odot\bm{H}$ should preserve sufficient channel information to support reconstruction.
If the masking pattern removes critical components of the channel, the remaining observations may fail to adequately characterize the underlying structure, rendering reliable reconstruction impossible.
Therefore, it is essential that the masking pattern preserves sufficient channel information, such that the intrinsic structure of the channel can be retained for WFM pretraining. 
Mathematically, this requirement can be formulated as ensuring that the masked observation $\bm{M} \odot \bm{H}$ contains sufficient information about the original channel $\bm{H}$, i.e.,
\begin{equation}
\mathcal{I}(\bm{M} \odot \bm{H}) \geq \mathcal{I}_{\min},
\label{chall1}
\end{equation}
where $\mathcal{I}(\cdot)$ denotes an information measure and $\mathcal{I}_{\min}$ represents the minimum information required to preserve the essential channel structure.

Besides, wireless channels exhibit diverse characteristics across different propagation environments. As a result, a fixed masking pattern may fail to preserve sufficient information for all channel realizations. To address this issue, the masking strategy should be adaptive to the channel structure, which can be formulated as a data-dependent masking function
\begin{equation}
\bm{M} = \mathcal{G}(\bm{H}),
\end{equation}
where $\mathcal{G}(\cdot)$ dynamically selects informative observations based on the underlying channel. 
Combining above constraints, the optimization objective (\ref{eq:pretrain_loss}) can be reformulated by solving
\begin{equation}
\begin{aligned}
\min_{\boldsymbol{\theta}_{\mathrm{e}},\,\boldsymbol{\theta}_{\mathrm{d}},\,\bm{M}} \quad
& \left\|
\bm{H}
-
f_{\mathrm{d}}\!\left(
f_{\mathrm{e}}\!\left(
\bm{M} \odot \bm{H};\, \boldsymbol{\theta}_{\mathrm{e}}
\right);\,
\boldsymbol{\theta}_{\mathrm{d}}
\right)
\right\|_{\mathrm{F}}^2 \\
\text{s.t.} \quad
& \mathcal{I}(\bm{M} \odot \bm{H}) \geq \mathcal{I}_{\min},\\
&\bm{M} = \mathcal{G}(\bm{H}).
\end{aligned}
\label{eq:pretrain_loss2}
\end{equation}

To solve the problem (\ref{eq:pretrain_loss2}), we first establish a theoretical framework to provide principled guidance for mask design from a theoretical perspective in Section III. Then, LoRM-WFM is proposed to explicitly incorporate the low-rank structure of wireless channels into a self-supervised learning framework built on MAE architecture. The detailed architecture and implementation of LoRM-WFM are presented
in Section IV.

\section{Low-Rank Masking Theorem}
This section establishes a theoretical framework that provides principled guidance for mask design. To facilitate the subsequent analysis, we first present the mathematical formulation of masked channels. Building upon this formulation, we establish a set of low-rank channel-aware theoretical conditions that guarantee the preservation of essential channel information under masking.

\subsection{Mathematical Formulation of Masked Channels}

From (\ref{eq:channel_model}), it can be observed that for an arbitrary multi-path component, its impact on the space-frequency channel can be expressed as the product of a frequency-domain vector and a spatial-domain vector. Specifically, the frequency-domain steering vector corresponding to the $l$-th path is given by
\begin{equation}
\bm{f}_{l}
=
\big[
1,\;
e^{-\mathrm{j}2\pi \Delta f \tau_{l}},\;
\ldots,\;
e^{-\mathrm{j}2\pi (N_{\mathrm{f}}-1)\Delta f \tau_{l}}
\big]^{\mathrm T}
\in \mathbb{C}^{N_{\mathrm{f}} \times 1},
\label{eq:freq_vector}
\end{equation}
where $\Delta f$ represents the subcarrier spacing.

Assuming that the BS is equipped with a UPA consisting of $N_{\mathrm{a}} = N_{\mathrm{h}} \times N_{\mathrm{v}}$ antennas, the spatial steering vector associated with the $l$-th path can be written as
\begin{equation}
\bm{a}_{l}
=
\bm{a}_{\mathrm{x}}(\phi_{l},\theta_{l})
\otimes
\bm{a}_{\mathrm{y}}(\phi_{l},\theta_{l})
\in \mathbb{C}^{N_{\mathrm{a}} \times 1},
\label{eq:spatial_vector}
\end{equation}
where $\bm{a}_{\mathrm{x}}(\phi_{l},\theta_{l})\in \mathbb{C}^{N_{\mathrm{h}} \times 1}$ and $\bm{a}_{\mathrm{y}}(\phi_{l},\theta_{l})\in \mathbb{C}^{N_{\mathrm{v}} \times 1}$ denote the horizontal and vertical steering vectors, respectively, defined as
\begin{align}
\bm{a}_{\mathrm{x}}(\phi_{l},\theta_{l})
&=
\big[
1,\;
e^{\mathrm{j} k d_{\mathrm{x}} u_{l}},\;
\ldots,\;
e^{\mathrm{j} k (N_{\mathrm{h}}-1)d_{\mathrm{x}} u_{l}}
\big]^{\mathrm T},
\\
\intertext{and}
\bm{a}_{\mathrm{y}}(\phi_{l},\theta_{l})
&=
\big[
1,\;
e^{\mathrm{j} k d_{\mathrm{y}} v_{l}},\;
\ldots,\;
e^{\mathrm{j} k (N_{\mathrm{v}}-1)d_{\mathrm{y}} v_{l}}
\big]^{\mathrm T}.
\end{align}
where $k = 2\pi/\lambda$ is the wavenumber, $u_{l} = \sin\theta_{l} \cos\phi_{l}$, $v_{l} = \sin\theta_{l} \sin\phi_{l}$, $\otimes$ denotes the Kronecker product, $d_{\mathrm{x}}$ and $d_{\mathrm{y}}$ represent the inter-element spacing along the horizontal and vertical directions, respectively, and $\lambda$ is the carrier wavelength.

Combining \eqref{eq:freq_vector} and \eqref{eq:spatial_vector}, the overall channel matrix $\bm{H}$ can be expressed as a superposition of outer products between the frequency-domain and spatial-domain components corresponding to different propagation paths, which can be denoted by
\begin{equation}
\bm{H}
=
\sum_{l=1}^{L} \tilde{\alpha}_{l} \, \bm{a}_{l} \bm{f}_{l}^{\mathrm T},
\label{eq:H_sum}
\end{equation}
where $\tilde{\alpha}_{l}$ represents the complex path gain of the $l$-th path.

To facilitate a unified analysis of constrained observations and reconstructability conditions, the channel matrix $\bm{H}$ is further vectorized as
\begin{equation}
\bm{h}
=
\operatorname{vec}(\bm{H})
\in
\mathbb{C}^{N_{\mathrm{a}} N_{\mathrm{f}} \times 1}.
\label{vecH}
\end{equation}
Substituting \eqref{eq:H_sum} into the above expression \eqref{vecH} yields
\begin{equation}
\begin{aligned}
\bm{h}
&=
\operatorname{vec}
\!\left(
\sum_{l=1}^{L} \tilde{\alpha}_{l} \, \bm{a}_{l} \bm{f}_{l}^{\mathrm T}
\right)
\\
&=
\sum_{l=1}^{L} \tilde{\alpha}_{l} \,
\operatorname{vec}
\!\left(
\bm{a}_{l} \bm{f}_{l}^{\mathrm T}
\right)
\\
&=
\sum_{l=1}^{L} \tilde{\alpha}_{l} \,
\left(
\bm{f}_{l} \otimes \bm{a}_{l}
\right).
\label{eq:h_vec}
\end{aligned}
\end{equation}

Accordingly, the space--frequency steering vector corresponding to the $l$-th path is defined as
\begin{equation}
\bm{b}_{l}
=
\bm{f}_{l} \otimes \bm{a}_{l}
\in
\mathbb{C}^{N_{\mathrm{a}} N_{\mathrm{f}} \times 1}.
\end{equation}

By stacking the steering vectors of all paths, the basis matrix is constructed as
\begin{equation}
\bm{B}
=
\big[
\bm{b}_1, \,
\bm{b}_2, \,
\ldots, \,
\bm{b}_{L}
\big]
\in
\mathbb{C}^{N_{\mathrm{a}} N_{\mathrm{f}} \times L}.
\end{equation}

Meanwhile, the path gain coefficients are aggregated into a vector
\begin{equation}
\boldsymbol{\alpha}
=
\big[
\tilde{\alpha}_1,\,
\tilde{\alpha}_2,\,
\ldots,\,
\tilde{\alpha}_{L}
\big]^{\mathrm T}
\in
\mathbb{C}^{L \times 1}.
\end{equation}

Consequently, the vectorized channel model can be compactly written as
\begin{equation}
\bm{h}
=
\bm{B}
\boldsymbol{\alpha},
\label{eq:h_Ba}
\end{equation}
where the matrix $\bm{B}$ captures the structural characteristics of the channel and is fixed for a given scenario. Thus, $\bm{B}$ contains critical channel information, while $\boldsymbol{\alpha}$ accounts for the instantaneous fading that changes over time.
In practical wireless propagation environments, the number of effective propagation paths $L$ is typically much smaller than the space--frequency dimensionality \cite{heath2016overview}, i.e., $L \ll N_{\mathrm{a}} N_{\mathrm{f}}$.  
Accordingly, $\bm{M}$ can be vectorized and diagonalized to form a masking matrix $\bm{P}_{\bm{M}}\in
\mathbb{R}^{N_{\mathrm{a}} N_{\mathrm{f}} \times N_{\mathrm{a}} N_{\mathrm{f}}}$, expressed as
\begin{equation}
\bm{P}_{\bm{M}}
=
\operatorname{diag}\!\big( \operatorname{vec}({\bm{M}}) \big)
=
\operatorname{diag}(m_1, \ldots, m_{N_{\mathrm{a}} N_{\mathrm{f}}})
,
\label{eq:mask_matrix}
\end{equation}
where $m_{i} \in \{0,1\}$ indicates the observation status of the $i$-th entry. Specifically, $m_{i} = 1$ means that the corresponding element is kept, whereas $m_{i} = 0$ indicates that it is masked.
Based on the masking matrix $\bm{P}_{\bm{M}}$, the masked channel can be written as
\begin{equation}
\bm{y}
=
\bm{P}_{\bm{M}} \bm{h}
=
\bm{P}_{\bm{M}} \bm{B} \boldsymbol{\alpha}.
\label{eq:masked_observation}
\end{equation}

The information-preservation requirement in (\ref{chall1}) can now be examined using the channel model $\bm h=\bm B\boldsymbol\alpha$. For a given full-column-rank basis $\bm B$, recovering the original channel is equivalent to determining the path coefficients $\boldsymbol\alpha$ from the masked observation $\bm y=\bm P_{\bm M}\bm B\boldsymbol\alpha$. Therefore, the masking operator should preserve sufficient information about these coefficients to support channel reconstruction. This requirement provides a concrete characterization of information preservation and motivates the following definition of a channel-reconstructable mask.

\subsection{Theoretical Analysis of Low-Rank Masking}

Based on the above formulation, we first define a channel-reconstructable mask with respect to a given channel basis. We then derive a rank condition to characterize whether a mask preserves sufficient channel information for reconstruction, followed by a necessary lower bound on the number of retained observations.

Specifically, we introduce the concept of a reconstructable mask to characterize whether the masked observations retain sufficient information to uniquely recover the original channel.
\begin{definition}\label{def:reconstructable_mask}
A masking matrix $\bm{P}_{\bm{M}}$ is said to be reconstructable
with respect to the basis matrix $\bm{B}$ if the mapping
\begin{equation}
\boldsymbol{\alpha} \mapsto \bm{P}_{\bm{M}} \bm{B} \boldsymbol{\alpha}
\end{equation}
is injective, where $\mapsto$ denotes the mapping from an input to its corresponding output.
Equivalently, for any $\boldsymbol{\alpha}_1, \boldsymbol{\alpha}_2$,
\begin{equation}
\bm{P}_{\bm{M}} \bm{B} \boldsymbol{\alpha}_1
=
\bm{P}_{\bm{M}} \bm{B} \boldsymbol{\alpha}_2
\;\Rightarrow\;
\boldsymbol{\alpha}_1 = \boldsymbol{\alpha}_2.
\end{equation}
\end{definition}

Specifically, to enable reliable reconstruction, the masking operator must preserve all these steering patterns. Otherwise, there exists a nonzero coefficient vector $\boldsymbol{\alpha} \neq \bm{0}$ such that
\begin{equation}
\bm{P}_{\bm{M}} \bm{B} \boldsymbol{\alpha} = \bm{0},
\end{equation}
which means that a physically valid channel component formed by certain propagation paths becomes completely unobservable after masking.
Therefore, the masking pattern must be carefully designed to ensure that all essential path-related channel components remain observable after masking, rather than being randomly selected.
Based on Definition~1, we derive the following rank condition to characterize whether a mask preserves sufficient channel information for reconstruction.

\begin{theorem} Let $\bm{B} = [\bm{b}_1, \bm{b}_2, \ldots, \bm{b}_{L}] \in \mathbb{C}^{N_{\mathrm{a}} N_{\mathrm{f}} \times L}$ denote the channel subspace basis matrix with $\operatorname{rank}(\bm{B}) = L$.  
The masking matrix $\bm{P}_{\bm{M}}$ is reconstructable
with respect to the basis matrix $\bm{B}$ if and only if
\begin{equation}
\operatorname{rank}(\bm{P}_{\bm{M}} \bm{B})
=
\operatorname{rank}(\bm{B})
=
L.
\label{eq:rank_condition}
\end{equation}
\end{theorem}

\begin{proof}
To prove Theorem~1, we analyze the necessity and sufficiency conditions separately to ensure that the derived condition is both logically complete and non-redundant.

\textbf{Necessity:}
Assume that the sampled channel is reconstructable. According to Definition~1, the channel $\bm{B}\boldsymbol{\alpha}$ can be uniquely recovered for any coefficient vector $\boldsymbol{\alpha}$. Suppose that 
\begin{equation}
\operatorname{rank}(\bm{P}_{\bm{M}}\bm{B}) < L.
\end{equation}
Then there exists a non-zero vector $\delta\boldsymbol{\alpha} \neq 0$ such that
\begin{equation}
\bm{P}_{\bm{M}}\bm{B}\delta\boldsymbol{\alpha} = 0.
\label{zero}
\end{equation}

Consider the same channel basis $\bm{B}$ and two different coefficient vectors, denoted by $\bm{h}_1 = \bm{B}\boldsymbol{\alpha}$ and $\bm{h}_2 = \bm{B}(\boldsymbol{\alpha}+\delta\boldsymbol{\alpha})$.
Under the same masking operator $\bm{P}_{\bm{M}}$, the masked observations are
\begin{equation}
\bm{P}_{\bm{M}}\bm{h}_1 = \bm{P}_{\bm{M}}\bm{B}\boldsymbol{\alpha},
\label{eq:app_thm1_h1}
\end{equation}
and
\begin{equation}
\bm{P}_{\bm{M}}\bm{h}_2
= \bm{P}_{\bm{M}}\bm{B}(\boldsymbol{\alpha}+\delta\boldsymbol{\alpha})
= \bm{P}_{\bm{M}}\bm{B}\boldsymbol{\alpha}+\bm{P}_{\bm{M}}\bm{B}\delta\boldsymbol{\alpha}.
\label{eq:app_thm1_h2}
\end{equation}

Substituting \eqref{zero} into \eqref{eq:app_thm1_h2} yields
\begin{equation}
\bm{P}_{\bm{M}}\bm{h}_1 = \bm{P}_{\bm{M}}\bm{h}_2.
\end{equation}

However, $\bm{h}_1 \neq \bm{h}_2$ while $\bm{P}_{\bm{M}}\bm{h}_1 = \bm{P}_{\bm{M}}\bm{h}_2$, which means that the masked observation cannot uniquely determine the original channel. This contradicts the reconstructability requirement in Definition~1.
Therefore, the assumption is invalid, and it must hold that
\[
\operatorname{rank}(\bm{P}_{\bm{M}}\bm{B})=L.
\]

\textbf{Sufficiency:}
Assume that
$\operatorname{rank}(\bm{P}_{\bm{M}}\bm{B})=\operatorname{rank}(\bm{B})=L,$
where $\bm{P}_{\bm{M}}\bm{B} \in \mathbb{C}^{N_{\mathrm{a}} N_{\mathrm{f}} \times L}$.
This implies that the columns of $\bm{P}_{\bm{M}}\bm{B}$ are linearly independent. Therefore, there exists a left inverse matrix
$\bm{L} \in \mathbb{C}^{L \times N_{\mathrm{a}} N_{\mathrm{f}}}$
such that
\begin{equation}
\bm{L}\bm{P}_{\bm{M}}\bm{B} = \bm{I}_L .
\end{equation}
where $\bm{I}_L$ denotes the $L \times L$ identity matrix..
For any masked channel observation $\tilde{\bm{h}} = \bm{P}_{\bm{M}}\bm{h} = \bm{P}_{\bm{M}}\bm{B}\boldsymbol{\alpha}$, multiplying both sides by $\bm{L}$ gives
\begin{equation}
\bm{L}\tilde{\bm{h}} = \bm{L}\bm{P}_{\bm{M}}\bm{B}\boldsymbol{\alpha}.
\end{equation}

Substituting the previous equation, we obtain $\boldsymbol{\alpha} = \bm{L}\tilde{\bm{h}}$. Multiplying both sides by the basis matrix $\bm{B}$ yields
\begin{equation}
\bm{B}\boldsymbol{\alpha} = \bm{B}\bm{L}\tilde{\bm{h}} = \bm{h}.
\end{equation}

This provides an explicit reconstruction operator $\bm{B}\bm{L}$ that uniquely recovers $\bm{h}$ from the masked observation $\tilde{\bm{h}}$. Therefore, the original channel can be uniquely reconstructed when $\operatorname{rank}(\bm{P}_{\bm{M}}\bm{B})=L$, which proves the reconstructability defined in Definition~1.
\end{proof}

This theorem indicates that as long as the masking operator preserves the full column rank of the channel subspace, the underlying channel representation remains reconstructable in theory. Once the subspace structure is preserved after masking, there exists a linear inverse mapping that recovers the original subspace representation.
Theorem~1 provides a theoretical condition for preserving sufficient channel information under masking. 
The linear recovery operator in the proof establishes that reconstruction is possible when this condition is satisfied, assuming that the channel basis $\bm B$ is known. 
However, CSI reconstruction is used here as a self-supervised learning task to learn transferable channel representations, rather than as the sole objective. 
The existence of a linear recovery operator does not by itself provide such representations or establish their usefulness for downstream tasks. Therefore, the rank condition guides mask design, while the encoder--decoder network uses masked reconstruction to learn representations that support different wireless tasks.

Based on Theorem~1 above, a fundamental question naturally follows: 
For a given masking pattern, how should the masking ratio be chosen to guarantee channel reconstruction?
In masked representation learning, the masking ratio $r$ refers to the proportion of channel entries that are removed by the masking operator. 
This parameter plays a crucial role in determining the quality of the learned representations.
If $r$ is high, important channel components may be removed, making accurate reconstruction difficult and preventing the model from learning meaningful representations. 
Conversely, if $r$ is low, the learning task becomes trivial and the model may fail to capture the underlying channel structure.
In most existing WFM designs, the masking ratio $r$ is typically determined empirically through extensive experiments. 
In contrast, we provide a theoretical condition that characterizes the minimum mask cardinality required for WFM pretraining .

\begin{corollary}
Assume that the masking matrix $\bm{P}_{\bm{M}}$ satisfies the reconstruction condition stated in Theorem~1. A necessary condition for Theorem~1 is
\begin{equation}
\|\bm{P}_{\bm{M}}\|_0 \ge L.
\label{eq:min_obs}
\end{equation}
Equivalently, in terms of the masking ratio $r$, it requires
\begin{equation}
r \le 1 - \frac{L}{N_a N_f}.
\end{equation}
\end{corollary}

\begin{proof}
By basic properties of matrix rank, for any two matrices $\bm{X}$ and $\bm{Y}$, the rank of their product satisfies
\begin{equation}
\operatorname{rank}(\bm{X}\bm{Y})
\le
\min\!\big( \operatorname{rank}(\bm{X}), \operatorname{rank}(\bm{Y}) \big).
\label{eq:rank_ineq}
\end{equation}

Since $\bm{P}_{\bm{M}}$ is a diagonal matrix with binary entries, its rank equals the number of nonzero diagonal elements, i.e.,
\begin{equation}
\operatorname{rank}(\bm{P}_{\bm{M}}) = \|\bm{P}_{\bm{M}}\|_0.
\end{equation}
Substituting into \eqref{eq:rank_ineq} yields
\begin{equation}
\operatorname{rank}(\bm{P}_{\bm{M}}\bm{B})
\le
\min\!\big( \|\bm{P}_{\bm{M}}\|_0,\, L \big).
\end{equation}
Under the rank condition $\operatorname{rank}(\bm{P}_{\bm{M}}\bm{B}) = \operatorname{rank}(\bm{B}) = L$, it follows that $\|\bm{P}_{\bm{M}}\|_0 \ge L$, which completes the proof.
\end{proof}

\begin{figure*}[t!]
\centering
\includegraphics[width= 0.95\linewidth]{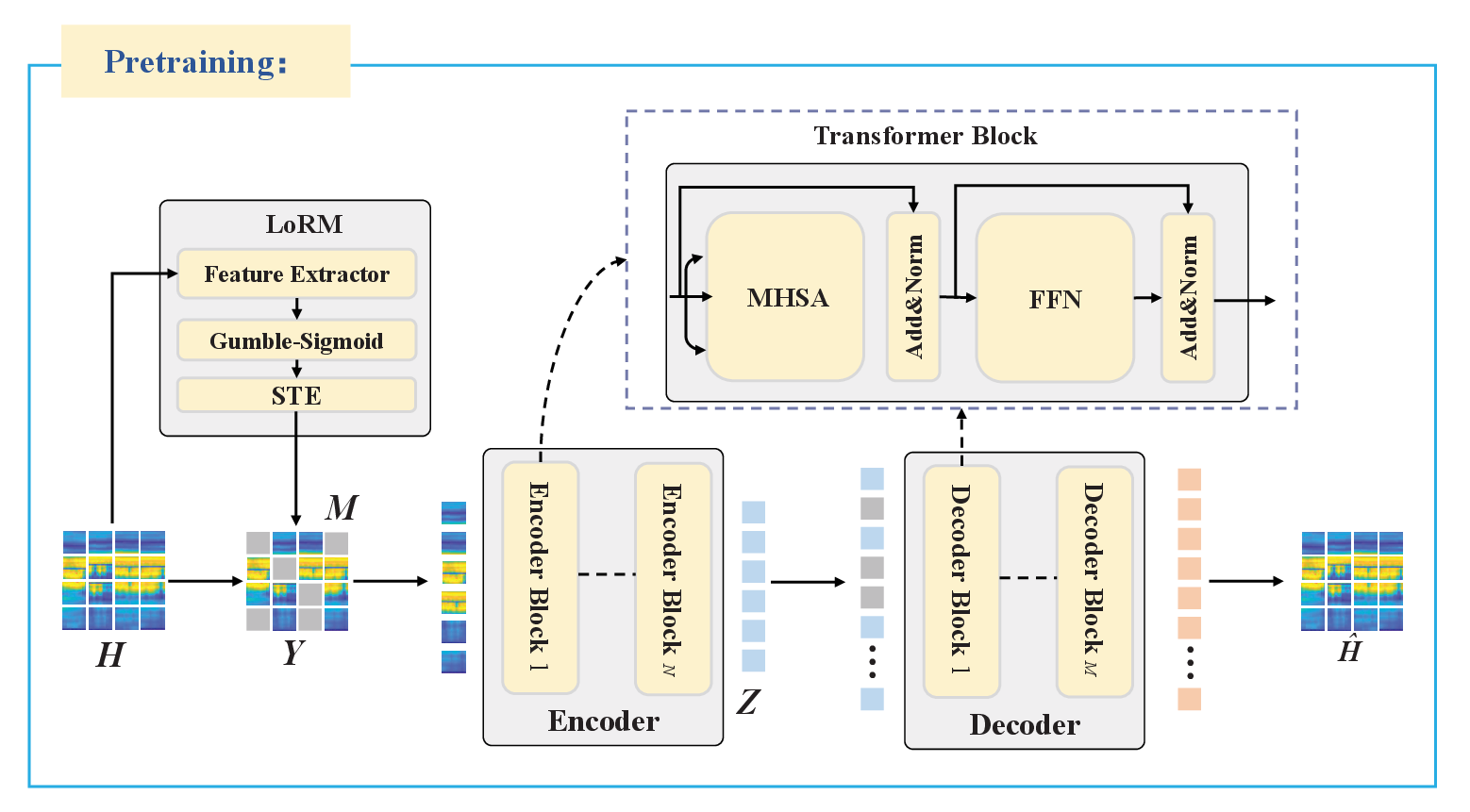}
\caption{Illustration of the proposed LoRM-WFM.}
\label{LoRM-WFM}
\end{figure*}

In summary, Theorem~1 establishes a low-rank reconstruction condition for preserving channel information under masking and Corollary~1 characterizes the minimum observation budget required for reconstruction. Together, these results provide a systematic theoretical foundation for mask design in self-supervised learning.
Therefore, the reconstruction error in (\ref{eq:pretrain_loss2}) is used as the loss function, while the conditions in (\ref{eq:rank_condition})-(\ref{eq:min_obs}) are imposed as constraints, leading to the following constrained optimization problem.
\begin{equation}
\begin{aligned}
\min_{\boldsymbol{\theta}_{\mathrm{e}},\,\boldsymbol{\theta}_{\mathrm{d}},\,\bm{M}} \quad
& \left\|
\bm{H}
-
f_{\mathrm{d}}\!\left(
f_{\mathrm{e}}\!\left(
\bm{M} \odot \bm{H};\, \boldsymbol{\theta}_{\mathrm{e}}
\right);\,
\boldsymbol{\theta}_{\mathrm{d}}
\right)
\right\|_{\mathrm{F}}^2 \\
\text{s.t.} \quad
& \operatorname{rank}(\bm{P}_{\bm{M}} \bm{B})=L,\\
& r \le 1- \frac{L}{{N_{\mathrm{a}} N_{\mathrm{f}}}}.
\end{aligned}
\label{eq:pretrain_loss3}
\end{equation}

However, the low-rank reconstruction condition in (\ref{eq:rank_condition}) is inherently non-differentiable \cite{losscandes}, which makes it difficult to incorporate directly into the training of WFM. Besides, the mask matrix is a binary discrete variable.
Directly optimizing such discrete variables prevents gradient propagation.
To address this issue, we propose LoRM-WFM with LoRM to leverage the above theory to guide the pretraining of WFMs in Section IV.

\section{LoRM-WFM}
This section first introduces the overall architecture of LoRM-WFM. Then, LoRM is proposed, which leverages the theory to guide the training of WFMs. Finally, the downstream fine-tuning objectives and inference configurations are presented.


\subsection{Overview of LoRM-WFM}

Fig. \ref{LoRM-WFM} illustrates the pretraining architecture of the proposed LoRM-WFM, where LoRM is integrated into the pretraining stage to generate theory-guided masks.
Specifically, the input CSI is first fed into the LoRM module to produce a reconstructability-aware mask, and the masked CSI is then processed by the encoder-decoder backbone to learn robust channel representations through reconstruction. As illustrated in Fig.~\ref{LoRM-WFM}, the encoder–decoder backbone consists of $N$ encoder blocks and $M$ decoder blocks, each of which adopts a Transformer encoder architecture. Each block comprises a multi-head self-attention (MHSA) module and a feed-forward network (FFN), together with residual connections and layer normalization for stable training. The self-attention mechanism captures long-range dependencies among patches in the spatial–frequency domain, enabling effective modeling of the global coupling structures induced by multipath propagation. During fine-tuning, task-specific CSI observations are passed to the pretrained encoder, and lightweight task-specific heads are attached to support different downstream tasks. The inputs are partially observed CSI for reconstruction, multi-BS CSI for localization, and historical CSI for prediction.

\begin{figure}[t!]
\centering
\includegraphics[width= 0.95\linewidth]{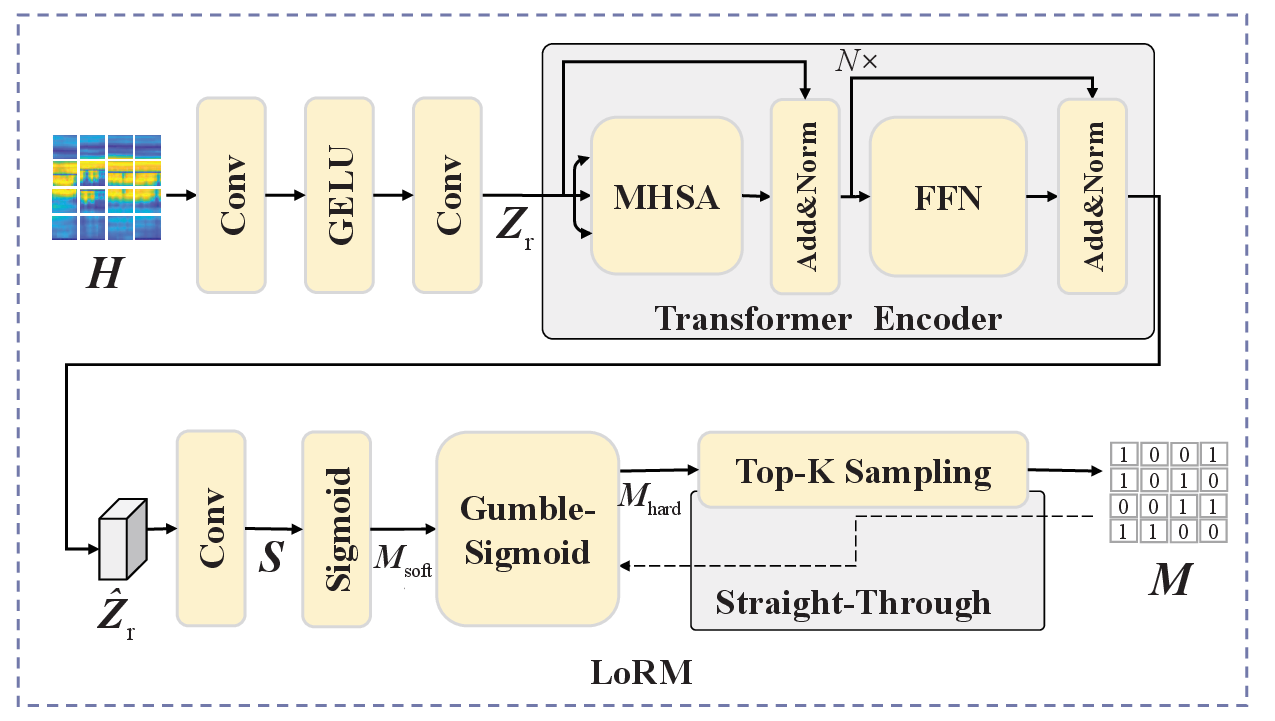}
\caption{Architecture of the proposed LoRM module.}
\label{LoRM}
\end{figure}

\subsection{LoRM}
To address the non-differentiability of the reconstruction condition in (\ref{eq:rank_condition}), which makes end-to-end training challenging, we propose LoRM to use a neural network to adaptively learn masking that satisfy the low-rank reconstruction condition during training, thereby improving the pre-training of the foundation model. Specifically, a small transformer is first used to extract features from the input CSI, capturing the array direction structure and frequency-domain delay clusters. Then, the Gumbel–Sigmoid function is adopted to relax the discrete binary mask generation into a differentiable probabilistic process, producing a soft mask that allows gradient backpropagation. Finally, a Top-$K$ selector is applied to choose the most important positions from the soft mask.

The detailed architecture of LoRM is illustrated in Fig. \ref{LoRM}. As shown in Fig. \ref{LoRM}, with input channel 
${ \bm{H} \in \mathbb{C}^{N_{\mathrm{a}} \times N_{\mathrm{f}}}}$, 
a convolutional encoding module is first employed to extract local 
structural features, producing the representation 
$\bm{Z}_{\mathrm{r}} \in \mathbb{R}^{C \times N_{\mathrm{a}} \times N_{\mathrm{f}}}$.
Then, to further model the global correlations among different
multipath components, the feature map 
$\bm{Z}_{\mathrm{r}} \in \mathbb{R}^{C \times N_{\mathrm{a}} \times N_{\mathrm{f}}}$ 
is fed into a Transformer encoder. 
Through MHSA and FFN,  a global feature representation 
$\hat{\bm{Z}}_{\mathrm{r}} \in \mathbb{R}^{C \times N_{\mathrm{a}} \times N_{\mathrm{f}}}$ 
is obtained, which can be expressed as
\begin{equation}
\hat{\bm{Z}}_{\mathrm{r}} = f_{\mathrm{m}}(\bm{Z}_{\mathrm{r}}; \psi).
\label{eq:mask_features}
\end{equation}
where $f_{\mathrm{m}}(\cdot;\psi)$ denotes the function corresponding to the 
Transformer encoder, and $\psi$ represents the parameters of the encoder. 
Since the mask matrix is a two-dimensional single-channel map, the 
encoder feature $\hat{\bm{Z}}_{\mathrm{r}}$ is further projected along the 
channel dimension into a single-channel score map 
$\bm{S} \in \mathbb{R}^{N_{\mathrm{a}} \times N_{\mathrm{f}}}$ using a $1 \times 1$ 
convolution, which can be written as
\begin{equation}
\bm{S} = \text{Conv2d}(\hat{\bm{Z}}_{\mathrm{r}}).
\label{eq:mask_scores}
\end{equation}

Since the numerical distribution of $\bm{S} \in \mathbb{R}^{N_{\mathrm{a}} \times N_{\mathrm{f}}}$ 
may vary significantly, its values can be either too large or too small, 
which may lead to gradient explosion or vanishing gradients and make it 
difficult to interpret directly as sampling probabilities. 
Therefore, LoRM further applies a sigmoid activation function to 
normalize $\bm{S}$ into the range $[0,1]$, producing a continuous 
soft mask $\bm{M}_{\text{soft}}$, expressed as
\begin{equation}
\bm{M}_{\text{soft}} = \sigma(\bm{S}) \in [0,1]^{N_{\mathrm{a}} \times N_{\mathrm{f}}},
\label{eq:mask_probabilities}
\end{equation}
where $\sigma(z)=\frac{1}{1+e^{-z}}$ ensures that the output lies in the
range $[0,1]$. A larger value indicates that the corresponding position
is more likely to be kept. The use of the sigmoid function also
maintains the differentiability of $\bm{S}$, enabling the mask
generation module to be trained end-to-end and adaptively adjust the
sampling strategy according to the reconstruction error.

Although the obtained soft mask $\bm{M}_{\text{soft}}$
lies in $[0,1]$ and can be interpreted as sampling probabilities, it
cannot be directly used as a binary sampling mask for FM pretraining. Therefore, the continuous probabilities need to be further
approximated by a discrete binary sampling decision. To ensure that this
process remains differentiable for gradient-based optimization, LoRM further introduces a Gumbel-Sigmoid operation to approximate the soft
mask by a binary mask $\bm{M}_{\text{hard}}$, expressed as
\begin{equation}
\bm{M}_{\text{hard}}
=
\sigma\!\left(
\frac{\log(\bm{M}_{\text{soft}})
-
\log(1-\bm{M}_{\text{soft}})
+ g}{\tau}
\right),
\label{eq:mask_relaxation}
\end{equation}
where $g \sim \mathrm{Gumbel}(0,1)$ denotes Gumbel noise used to
simulate the stochastic sampling process, and $\tau$ is the temperature
parameter controlling the degree of discretization. As $\tau$ approaches
zero, $\bm{M}_{\text{hard}}$ becomes increasingly close to
binary values $\{0,1\}$. Through this operation, LoRM approximates
the discrete sampling process while preserving differentiability,
allowing the mask generation to be optimized during training.

To satisfy the minimum observation constraint derived in Corollary~1,
LoRM further applies a Top-$K$ selection mechanism after
obtaining the approximate binary mask $\bm{M}_{\text{hard}}$.
This explicitly retain only the $V$ most significant locations, forming the final observation
mask. The operation can be expressed as
\begin{equation}
\bm{M} = \text{TopK}(\bm{M}_{\text{hard}}, V),
\label{eq:mask_topk}
\end{equation}
where $\text{TopK}(\cdot, V)$ selects the $V$ largest elements and sets
them to $1$, while the remaining positions are set to $0$. Here $V$
denotes the number of ones in the mask matrix. According to
Corollary~1, $V$ must satisfy $V \geq L$.

However, since the Top-$K$ operation is inherently non-differentiable,
its gradient cannot be directly propagated during backpropagation,
which prevents the mask generator from being updated through gradient
descent. To address this issue, we adopt the STE to construct a differentiable approximation of the Top-$K$
operation. Specifically, the true Top-$K$ selection is applied during
the forward pass, while the gradients are directly propagated to
$\bm{M}_{\text{hard}}$ during backpropagation, expressed as
\begin{equation}
\bm{M}
=
\bm{M}
+
(\bm{M}_{\text{hard}} - \bm{M}_{\text{hard}}.\text{detach()}),
\label{eq:mask_ste}
\end{equation}
where $\text{detach}(\cdot)$ blocks gradient propagation through the
corresponding path, preserving the forward computation while preventing
gradients from flowing through that branch.

Through the combination of the Top-$K$ selection and the STE, the mask generation module becomes trainable while enforcing
the observation budget constraint.

\subsection{LoRM-WFM Training Objective}
The objective of LoRM-WFM pretraining is to reconstruct the full CSI
from partially observed measurements while satisfying the
reconstructability constraints derived in Section III.

Although the Top-$K$ selection combined with the straight-through
estimator makes the mask generator trainable, the condition
$\operatorname{rank}(\bm{P}_{\bm{M}}\bm{B}) = L$
still cannot directly guide the mask update. This is because the rank
operator is discrete and non-differentiable \cite{losscandes}, whose value changes
abruptly and therefore cannot provide continuous optimization signals
for gradient-based learning.

To address this issue, we introduce a differentiable approximation of the rank-preservation condition. 
According to Theorem 1, the masking operator should satisfy
$\operatorname{rank}(\bm{P}_M\bm{B})=L.$
For the binary observation mask $\bm{m}=\operatorname{vec}(\bm{M})$, we have
$\bm{P}_M^H\bm{P}_M=\operatorname{diag}(\bm{m})$.
Based on Theorem 1, the above condition is equivalent to
\begin{equation}
\det\left(
\bm{B}^H\operatorname{diag}(\bm{m})\bm{B}
\right)>0,
\end{equation}
where $\det(\cdot)$ denotes the determinant of a matrix.
Therefore, maximizing the determinant of the masked Gram matrix encourages the preservation of independent channel subspace components. 
To obtain a numerically stable and differentiable objective, we introduce the following normalized negative Log-Det loss, which can be denoted by
\begin{equation}
\label{eq:rank_loss}
\mathcal{L}_{\mathrm{rank}}
=
-\frac{1}{L}
\log
\frac{
\det\left(
\bm{B}^H\operatorname{diag}(\bm{m})\bm{B}
+\epsilon\bm{I}_L
\right)
}{
\det\left(
\bm{B}^H\bm{B}
+\epsilon\bm{I}_L
\right)
},
\end{equation}
where $\epsilon>0$ is a small regularization parameter introduced for numerical stability. The denominator corresponds to the complete channel basis and serves as a normalization reference. Minimizing $\mathcal{L}_{\mathrm{rank}}$ encourages the masked Gram matrix to preserve the nonzero eigen-directions of the original channel subspace. In particular, the loss increases when the masking operation removes independent channel components or weakens their observability. Thus, the proposed Log-Det loss provides a differentiable surrogate for the rank-preservation condition, while also promoting numerical stability. With a finite $\epsilon$, it does not strictly guarantee exact rank preservation.

During pretraining, the channel basis matrix $\bm{B}$ can be estimated following the signal-subspace estimation principle of the multiple signal classification (MUSIC) algorithm~\cite{schmidt1986multiple}. Specifically, multiple CSI snapshots are collected within a locally stationary interval to compute the sample covariance matrix
\begin{equation}
\hat{\bm{R}}_h
=\frac{1}{T}\sum_{t=1}^{T}
\bm{h}_t\bm{h}_t^H,
\end{equation}
where $T$ denotes the number of snapshots. Under the channel model $\bm{h}_t=\bm{B}\bm{\alpha}_t+\bm{n}_t$, the covariance matrix satisfies
$\bm{R}_h=\bm{B}\bm{R}_{\alpha}\bm{B}^H+\sigma_n^2\bm{I}$
for spatially white noise independent of the channel coefficients. Therefore, under sufficient subspace excitation, the dominant eigenvectors of $\hat{\bm{R}}_h$ form an estimated basis $\hat{\bm{U}}_s$ satisfying
$\operatorname{span}(\hat{\bm{U}}_s)\approx\operatorname{span}(\bm{B})$, where $\operatorname{span}(\cdot)$ denotes the subspace spanned by the columns of its matrix argument.
Since the rank-preservation condition depends only on the channel subspace, $\hat{\bm{U}}_s$ can be used to construct the corresponding Log-Det loss without estimating individual propagation parameters. The channel subspace is only required during pretraining. For downstream inference, the pretrained encoder processes the available task-specific CSI observations without invoking LoRM or explicitly estimating the channel subspace.

Combining the reconstruction loss and the proposed rank-preservation loss, the overall pretraining objective of LoRM-WFM is formulated as
\begin{equation}
\begin{aligned}
\min_{\theta_e,\theta_d,\psi}\quad
& \left\|
\bm{H}
-
f_d\left(
f_e(\bm{M}\odot\bm{H};\theta_e);
\theta_d
\right)
\right\|_F^2
+
\lambda_{\mathrm{rank}}
\mathcal{L}_{\mathrm{rank}}\\
\mathrm{s.t.}\quad
& \bm{M}=\operatorname{TopK}(\bm{M}_{\mathrm{hard}},V),\\
& r\leq1-\frac{L}{N_aN_f},
\end{aligned}
\end{equation}
where $\lambda_{\mathrm{rank}}$ controls the trade-off between reconstruction fidelity and rank preservation, and $\psi$ denotes the parameters of the LoRM module.

\subsection{Downstream Adaptation and Inference Configuration}
After pretraining, the learned representation can be adapted to
downstream wireless tasks through task-specific fine-tuning with the pretrained encoder frozen. Specifically, we present the implementation settings of LoRM-WFM for three representative downstream tasks: channel reconstruction, wireless localization, and channel prediction.

\begin{enumerate}

\item \textbf{Channel Reconstruction}: 
The objective is to recover the complete CSI tensor from partially observed CSI measurements. 
Given the ground-truth CSI $\bm{H}$ and the reconstructed CSI $\hat{\bm{H}}$, the training objective adopts the normalized mean square error (NMSE) loss defined as
\begin{equation}
\mathcal{L}_{\text{NMSE}} = 
\frac{\|\bm{H} - \hat{\bm{H}}\|_2^2}{\|\bm{H}\|_2^2}.
\end{equation}

\item \textbf{Wireless Localization}: 
The task aims to estimate the position of a user equipment (UE) based on CSI observations collected from four base stations. 
A lightweight task head consisting of a linear layer with two output neurons is attached to the pretrained WFM encoder. 
The model outputs a position vector $\hat{\bm{r}}^{(n)} \in \mathbb{R}^2$, where $n$ denotes the sample index. 
The training objective adopts the mean square error (MSE) loss
\begin{equation}
\mathcal{L}_{\text{MSE}} = 
\|\bm{r}^{(n)} - \hat{\bm{r}}^{(n)}\|_2^2.
\end{equation}

\item \textbf{Channel Prediction}: 
The task is to predict future CSI based on historical CSI observations. 
Specifically, given a sequence of past CSI measurements $\{\bm{H}_{t-k},\dots,\bm{H}_{t}\}$, the model predicts the CSI at the next time step $\hat{\bm{H}}_{t+1}$. 
A task-specific prediction head is attached to the WFM representation to generate the predicted CSI. 
The training objective also adopts the NMSE loss defined as
\begin{equation}
\mathcal{L}_{\text{NMSE}} = 
\frac{\|\bm{H}_{t+1} - \hat{\bm{H}}_{t+1}\|_2^2}{\|\bm{H}_{t+1}\|_2^2}.
\end{equation}

\end{enumerate}

During inference, the pretrained encoder and the fine-tuned task head are kept fixed.
For example, the collected CSI measurements are fed into the encoder using the same input format as during fine-tuning.
The resulting representation is then passed to the trained linear head with two output neurons to estimate the UE's two-dimensional position.
LoRM and the Log-Det regularization are used only during pretraining, so downstream inference requires neither learned mask generation nor explicit channel-subspace estimation.

\vspace{-3mm}
\section{Experiments}
In this section, we demonstrate the superiority of the proposed LoRM-WFM by numerical results.

\subsection{Experimental Setup}

\subsubsection{Dataset}
During the pre-training stage, we adopt the same publicly available simulation dataset as used in~\cite{liu2025wifo}. 
This dataset is generated using the QuaDRiGa platform according to the 3GPP channel model specifications. 
It considers a typical MISO-OFDM downlink communication system, where a UPA is configured as the BS transmit antenna. 
The dataset consists of 19 sub-datasets, denoted as D1–D19, which cover diverse wireless propagation environments. 
These datasets vary in several key parameters, including user mobility speed, antenna array size, number of subcarriers, scenario layout, and scatterer density, thereby capturing diverse wireless channel characteristics. 
Specifically, the first 16 sub-datasets (D1–D16) are used for model pre-training, while the remaining three datasets (D17–D19) are reserved for downstream task evaluation. Specifically, both the channel reconstruction and channel prediction tasks are evaluated on this dataset as test scenarios. 
To further validate the performance of the proposed model in real-world environments, the wireless localization task is evaluated on the measured DICHASUS dataset~\cite{dichasus2021}. This dataset is collected in a real indoor factory environment where four access points (APs) are deployed within the coverage area. The CSI measurements obtained from the four APs are used as inputs to estimate the position of the UE.

\subsubsection{Evaluation Metrics}

NMSE is a widely used metric in channel reconstruction and prediction to quantify the discrepancy between the predicted CSI and the ground-truth CSI.

For the wireless localization task, both the root mean square error (RMSE) and the cumulative distribution function (CDF) of the localization error are used for evaluation. 
The RMSE is defined as
\begin{equation}
\text{RMSE} = \sqrt{\frac{1}{N}\sum_{n=1}^{N}\|\mathbf{r}^{(n)}-\hat{\mathbf{r}}^{(n)}\|_2^2},
\end{equation}
where $\mathbf{r}^{(n)}$ and $\hat{\mathbf{r}}^{(n)}$ denote the ground-truth and estimated positions of the $n$-th sample, respectively. 
The CDF of the localization error is used to characterize the probability that the localization error is within a given threshold. 

\subsubsection{Model Deployment Details}

\begin{table}[t]
\centering
\caption{Pre-training parameters of LoRM-WFM}
\label{tab:pretrain}
\footnotesize
\setlength{\tabcolsep}{4pt}
\renewcommand{\arraystretch}{1.1}

\begin{tabular}{l c}
\hline
\textbf{Parameter} & \textbf{Value} \\
\hline
Optimizer & \makecell[l]{AdamW ($\beta_1 = 0.9$, $\beta_2 = 0.999$,\\ weight decay = 0.05)} \\
Batch size & 128 \\
Epochs & 200 \\
Learning rate schedule & Cosine decay (warmup = 5) \\
Base learning rate & $1 \times 10^{-4}$ \\
\hline
\end{tabular}
\end{table}

The proposed LoRM-WFM adopts a MAE architecture consisting of a 6-layer Transformer encoder and a 4-layer Transformer decoder. The hidden dimension of the model is set to 512. 
During the pre-training stage, the 16 datasets are divided into mini-batches with a batch size of 128. The detailed training hyperparameters are summarized in Table~\ref{tab:pretrain}.
For downstream task adaptation, we attach a lightweight task head implemented as a simple linear layer and fine-tune the model accordingly. 
All experiments are conducted on the same computing platform equipped with NVIDIA GeForce RTX 4090 GPUs.

\subsubsection{Baselines}

To comprehensively evaluate the proposed model, we compare it with several representative baselines for different downstream tasks.

\textbf{Channel Reconstruction:}
For the channel reconstruction task, we consider both WFM-based and conventional reconstruction methods as baselines, including WirelessGPT~\cite{yang2025wirelessgpt} and WiFo~\cite{liu2025wifo}, as well as lightweight neural network models such as Transformer and CNN. 
Specifically. WirelessGPT is a generative WFM designed for multi-task learning in integrated sensing and communication systems, which can be adapted to considered three downstream tasks. 
Besides, WiFo is a WFM which adopts a task-oriented masking strategy tailored for predictive modeling of wireless channels.  In addition to these WFM-based approaches, we include a lightweight Transformer and CNN as representative small neural networks. 
In addition, the classical Orthogonal Matching Pursuit (OMP) algorithm is included as a traditional sparse signal reconstruction baseline.

\textbf{Wireless Localization:}
For the localization task, we compare the proposed model with WirelessGPT~\cite{yang2025wirelessgpt}, a multilayer perceptron (MLP)-based method, and a Transformer-based localization model, which represent WFM and lightweight neural network localization approaches.

\textbf{Channel Prediction:}
For the channel prediction task, we consider both recent WFM approaches and conventional prediction methods as baselines, including WirelessGPT~\cite{yang2025wirelessgpt}, WiFo~\cite{liu2025wifo}, LLM4CP~\cite{liu2024llm4cp}, a lightweight Transformer-based predictor, and the classical Kalman filtering method. In particular, LLM4CP~\cite{liu2024llm4cp} performs channel prediction by fine-tuning a large language model to capture temporal channel dynamics. In addition to these WFM-based approaches, we include a lightweight Transformer as a representative small neural network predictor. Furthermore, Kalman filtering is adopted as a classical signal processing baseline for channel prediction.

\subsection{Performance Comparison}

To illustrate the effectiveness of the proposed LoRM-WFM,
we compare its performance with the baseline models with three tasks.

\begin{table}[t]
\centering
\caption{Channel Reconstruction Performance on different datasets}
\label{tab:CRtable}
\footnotesize
\setlength{\tabcolsep}{4pt}
\begin{tabular}{c|ccccccc}
\hline
\textbf{Dataset} & \textbf{LoRM-WFM} & \textbf{WirelessGPT} & \textbf{WiFo} & \textbf{Transformer} & \textbf{OMP} \\
\hline
D1  & \textbf{0.082} & 0.310 & 0.168 & 0.479 & 0.648\\
D2  & \textbf{0.068} & 0.205 & 0.122 & 0.435 & 0.250\\
D3  & \textbf{0.072} & 0.178 & 0.141 & 0.199 & 0.177\\
D4  & \textbf{0.086} & 0.327 & 0.098 & 0.254 & 0.560\\
D5  & \textbf{0.093} & 0.186 & 0.209 & 0.454 & 0.232\\
D6  & \textbf{0.066} & 0.235 & 0.119 & 0.417 & 0.175\\
D7  & \textbf{0.093} & 0.344 & 0.109 & 0.288 & 0.814\\
D8  & \textbf{0.069} & 0.205 & 0.104 & 0.348 & 0.328\\
D9  & \textbf{0.114} & 0.337 & 0.203 & 0.461 & 0.632\\
D10 & \textbf{0.070} & 0.216 & 0.125 & 0.454 & 0.164\\
D11 & \textbf{0.115} & 0.441 & 0.280 & 0.419 & 1.036\\
D12 & \textbf{0.078} & 0.229 & 0.098 & 0.155 & 0.411\\
D13 & \textbf{0.076} & 0.231 & 0.106 & 0.440 & 0.222\\
D14 & \textbf{0.090} & 0.275 & 0.146 & 0.290 & 0.694\\
D15 & \textbf{0.067} & 0.204 & 0.091 & 0.109 & 0.210\\
D16 & \textbf{0.109} & 0.615 & 0.409 & 0.224 & 1.103\\
\hline
\textbf{Average} & \textbf{0.084} & 0.284 & 0.158 & 0.339 & 0.478 \\
\hline
\end{tabular}
\end{table}

\textbf{Improvements on the channel reconstruction task.} 
Table. \ref{tab:CRtable} shows the NMSE performance of all compared methods on D1-D16 on the channel reconstruction task. 
To evaluate the reconstruction performance of the proposed LoRM-WFM model across multiple scenarios, we first consider the first 16 datasets (D1–D16), which share the same distribution as the pre-training dataset.
As shown in Table. \ref{tab:CRtable}, it can be observed that LoRM-WFM consistently achieves the best performance across all test cases. 
Compared with WirelessGPT\cite{yang2025wirelessgpt} and WiFo\cite{liu2025wifo}, LoRM-WFM achieves an average NMSE gain of 5.27 dB and 2.73 dB, respectively. This validates that the introduction of LoRM significantly enhances the WFM capability.
In comparison with deep learning methods, such as Transformer, LoRM-WFM achieves an average NMSE reduction of 6.05 dB. 
Compared with the conventional model-based method OMP, the reconstruction error is reduced by an average of 7.54 dB, demonstrating that the proposed model achieves more accurate channel reconstruction in complex propagation environments.
Overall, the results in Table \ref{tab:CRtable} demonstrate that LoRM-WFM effectively improves reconstruction performance in seen scenarios. In the following, we further extend the evaluation to unseen datasets (D17–D19) to examine the generalization capability of LoRM-WFM.
\begin{figure}[t]
    \centering
    \subfloat[D17 dataset]{%
        \includegraphics[width=0.48\linewidth]{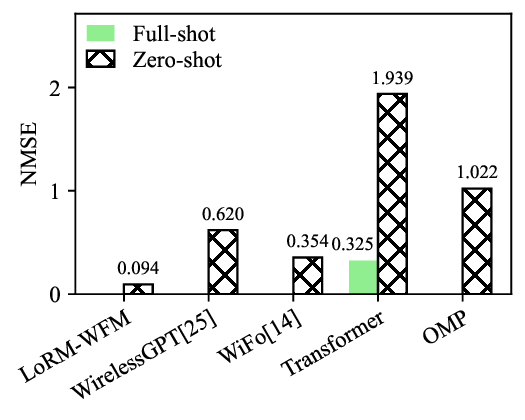}
        \label{TMR:sub1}
    }
    \subfloat[D18 dataset]{%
        \includegraphics[width=0.48\linewidth]{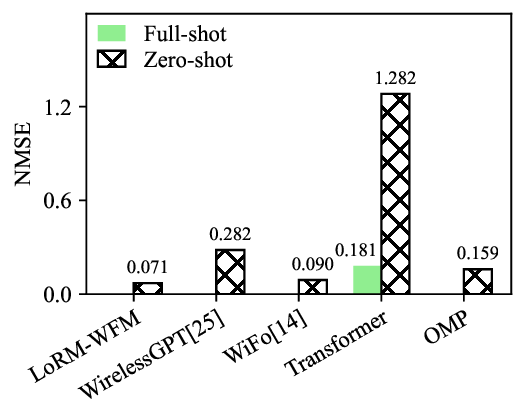}
        \label{TMR:sub2}
    }\\[0.5ex]
    \subfloat[D19 dataset]{%
        \includegraphics[width=0.48\linewidth]{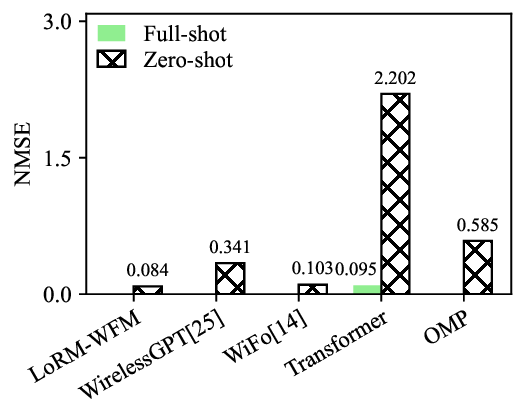}
        \label{TMR:sub3}
    }
    \caption{The zero-shot performance of channel reconstruction.}
    \label{TMR}
\end{figure}

The NMSE reconstruction performance of all methods on the unseen datasets (D17–D19) is illustrated in Fig. \ref{TMR}. From the overall results, LoRM-WFM consistently achieves the best performance across all three unseen environments.
Compared with WirelessGPT\cite{yang2025wirelessgpt} and WiFo\cite{liu2025wifo}, LoRM-WFM further achieves an average NMSE gain of 6.98 dB and 3.42 dB. This indicates that although WFM possess generalization ability, their performance remains limited when the masking strategy is purely random.
Compared with the Transformer-based approach, LoRM-WFM achieves substantial NMSE improvements in both zero-shot and full-shot scenarios, with average reductions of 13.38 dB and 3.83 dB, respectively. These results demonstrate its superior generalization capability over the Transformer-based method.
Overall, these results demonstrate that LoRM-WFM maintains stable performance advantages in unseen environments.

\begin{figure}[t!]
\centering
\includegraphics[width= 0.90\linewidth]{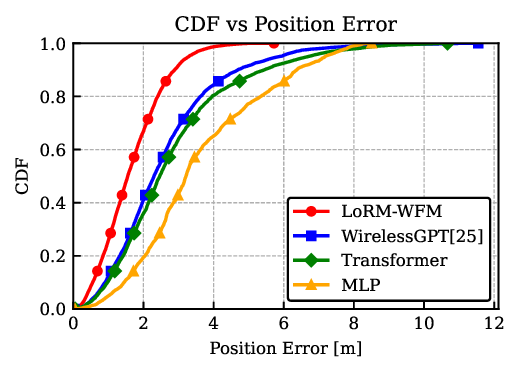}
\caption{CDF curves of localization errors for different baselines.}
\label{fig:loc_cdf}
\end{figure}

\textbf{Improvements on the wireless localization task.} 
Fig.~\ref{fig:loc_cdf} illustrates the CDF curves of localization errors for different baselines after fine-tuning on the real-world dataset.  
As shown in Fig.~\ref{fig:loc_cdf}, it can be observed that the proposed method consistently outperforms all baselines across the entire error range. In particular, LoRM-WFM achieves an average localization error of 1.66 m, corresponding to an improvement of 0.95 m compared to the WirelessGPT\cite{yang2025wirelessgpt}, indicating enhanced localization accuracy.
Overall, the CDF results validate that the proposed method improves average localization accuracy, which are critical for practical wireless localization systems.
\begin{table}[t]
\centering
\caption{Localization RMSE (m) under different training data ratios}
\label{tab:small_data_loc}
\renewcommand{\arraystretch}{1.2}
\setlength{\tabcolsep}{4pt}
\small
\begin{tabular}{c|cccc}
\hline
\makecell{\textbf{Training} \\ \textbf{Ratio}} & \textbf{LoRM-WFM} & \makecell{\textbf{WirelessGPT}\\ \textbf{\cite{yang2025wirelessgpt}}} & \textbf{Transformer} & \textbf{MLP} \\
\hline
10\% & \textbf{1.89} & 2.91 & 3.21 & 3.93 \\
30\% & \textbf{1.56} & 2.15 & 2.29 & 2.41 \\
50\% & \textbf{1.44} & 1.94 & 1.95 & 1.97 \\
\hline
\end{tabular}
\end{table}

Besides, to further validate the advantage of the proposed foundation model in low-data regimes, Table~\ref{tab:small_data_loc} reports the RMSE under different training dataset sizes. As shown in Table~\ref{tab:small_data_loc}, the proposed method consistently achieves lower localization errors when the available training data is limited.
In particular, LoRM-WFM achieves an RMSE of 1.89 m using 10\% of the training data, whereas Transformer and MLP achieve 1.95 m and 1.97 m, respectively, even with 50\% of the training data. This comparison supports the data efficiency of the proposed model at the evaluated training ratios.
Furthermore, compared with WirelessGPT\cite{yang2025wirelessgpt}, LoRM-WFM reduces localization RMSE by 1.02 m at the 10\% training ratio, with reductions of 0.59 m and 0.50 m at the 30\% and 50\% ratios, respectively. These results demonstrate improved localization performance under the evaluated limited-data settings.
\begin{figure}[t!]
\centering
\includegraphics[width= 0.90\linewidth]{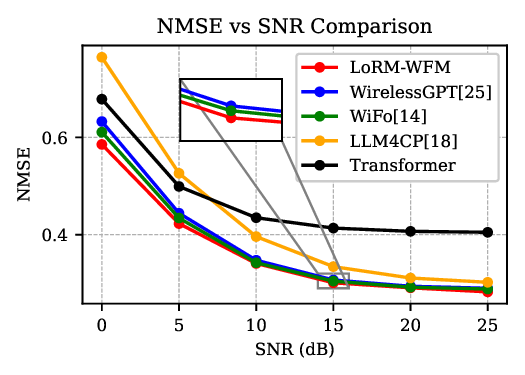}
\caption{NMSE performance comparison of different methods for channel prediction under varying SNR conditions.}
\label{fig:cp_nmse}
\end{figure}

\textbf{Improvements on the channel prediction task.}
Fig.~\ref{fig:cp_nmse} illustrates the NMSE performance of different methods under varying signal-to-noise ratio (SNR) conditions. As shown in Fig.~\ref{fig:cp_nmse}, the proposed method consistently outperforms all baselines across the entire SNR range.
It can be observed that the NMSE decreases as the SNR increases and gradually converges to a performance floor. 
In particular, when SNR is 0 dB, Fig.~\ref{fig:cp_nmse} shows
LoRM-WFM can achieve up to 0.33 dB, 0.21 dB, 1.15 dB, and 0.64 dB NMSE gains compared to WirelessGPT\cite{yang2025wirelessgpt}, WiFo\cite{liu2025wifo}, LLM4CP\cite{liu2024llm4cp}, and Transformer, respectively.
It is worth noting that the performance gain in channel prediction is less pronounced than that observed in the previous tasks. This is mainly because channel prediction is more strongly related to temporal dependencies, rather than the quality of the learned space-frequency representations.

\vspace{-3mm}
\subsection{Ablation Experiments}
To further investigate the contribution of each component to the overall performance improvement, we conduct ablation studies by selectively disabling specific data generation modules. In this experiment, we progressively remove or modify key components of LoRM-WFM, including removing the theoretical framework (LoRM-WFM w/o TF), removing the LoRM (LoRM-WFM w/o LoRM), and removing both the theoretical framework and the LoRM (LoRM-WFM w/o both).
\begin{table}[t]
\centering
\caption{Ablation Study of LoRM-WFM}
\label{tab:ablation}
\renewcommand{\arraystretch}{1.2}
\small
\begin{tabular}{c|cccc}
\hline
\textbf{Metric} & \textbf{LoRM-WFM} & \textbf{w/o TF} & \textbf{w/o LoRM} & \textbf{w/o both}\\
\hline
NMSE & 0.083 & 0.159 & 0.225 & 0.298 \\
\hline
\end{tabular}
\end{table}

\vspace{-2mm}
Tab. \ref{tab:ablation} presents the overall ablation results on CR task. It can be observed that removing the TF leads to a significant degradation with an NMSE increase of approximately 2.82 dB. The degradation demonstrates that the low-rank reconstruction condition is a key factor in enabling the model to preserve essential channel structures. 
In contrast, removing LoRM results in an NMSE degradation of about 4.33 dB. This indicates that the low-rank reconstruction condition plays a crucial role in performance improvement.
Furthermore, removing both components leads to an even more pronounced performance drop, suggesting that the LoRM and the theoretical framework jointly contribute to the effectiveness. 
Overall, ablation results reveal that performance gains of LoRM-WFM highlight importance of combining WFM design with low-rank structure.

\begin{table}[t]
\centering
\caption{Comparison of the reported rank metric across datasets}
\label{tab:rank_comparison}
\renewcommand{\arraystretch}{1.1}
\setlength{\tabcolsep}{5pt}
\small
\begin{tabular}{c|ccc}
\hline
\textbf{Dataset} & \makecell{\textbf{Original data}} & \makecell{\textbf{LoRM-WFM}} & \makecell{\textbf{Random mask}} \\
\hline
D1 & 12.83 & 11.27 & 7.12 \\
D2 & 6.75 & 6.54 & 5.58 \\
D3 & 8.67 & 8.11 & 4.08 \\
D4 & 13.58 & 12.47 & 7.91 \\
D5 & 4.02 & 3.56 & 3.13 \\
D6 & 7.16 & 7.00 & 5.67 \\
D7 & 14.58 & 13.31 & 8.89 \\
D8 & 14.13 & 13.17 & 6.95 \\
D9 & 13.29 & 11.38 & 7.71 \\
D10 & 5.45 & 5.21 & 4.54 \\
D11 & 13.36 & 12.71 & 11.40 \\
D12 & 15.22 & 14.03 & 7.34 \\
D13 & 5.77 & 5.62 & 4.52 \\
D14 & 14.16 & 13.14 & 9.53 \\
D15 & 10.28 & 9.88 & 5.13 \\
D16 & 16.31 & 15.56 & 14.17 \\
D17 & 15.18 & 14.48 & 12.86 \\
D18 & 7.81 & 7.59 & 6.15 \\
D19 & 15.27 & 14.09 & 9.44 \\
\hline
\end{tabular}
\end{table}

To validate the low-rank structure preservation, Table~\ref{tab:rank_comparison} compares the rank values of $\bm{B}$ before masking, after applying LoRM, and after random masking across D1--D19.
LoRM-WFM yields higher rank values than random masking across all 19 datasets and remains closer to the original data, indicating better preservation of the rank structure with the reported metric.

\begin{table}[t]
\centering
\caption{Comparison of model complexity and inference latency of each
batch}
\label{tab:params}
\scriptsize
\setlength{\tabcolsep}{3.5pt}
\begin{tabular}{c|ccccc}
\hline
\textbf{Metric} & \textbf{LoRM-WFM} & \makecell{\textbf{WirelessGPT}\\ \textbf{\cite{yang2025wirelessgpt}}} & \makecell{\textbf{WiFo}\\ \textbf{\cite{liu2025wifo}}} & \textbf{Transformer} & \textbf{OMP}\\
\hline
Params(M) & 21.43 & 21.38 & 21.30 & 0.27 & - \\
\hline
FLOPS(G) & 3.42 & 2.64 & 2.64 & 0.07 & - \\
\hline
Inference time(ms) & 14.46 & 12.91 & 11.78 & 8.68 & 117.24 \\
\hline
\end{tabular}
\end{table}

\vspace{-3mm}
\subsection{Model Complexity and Inference Cost}

To further evaluate the system overhead of the proposed model, we compare the parameter size and inference latency of different methods, as summarized in Table \ref{tab:params}. It can be observed that the conventional method OMP involves almost no trainable parameters. However, its inference process requires iterative process, which results in significantly higher inference latency compared to deep learning-based approaches.
For deep learning methods such as Transformer, the parameter sizes are relatively small, leading to efficient inference. 
In contrast, WFM approaches generally involve larger model sizes with high generation performance. 
Compared with existing WFMs, LoRM-WFM achieves superior reconstruction accuracy without incurring a substantial increase in inference latency of the model.

\vspace{-1.5mm}
\section{Conclusion}

In this paper, we have proposed LoRM-WFM, which has designed a low-rank masking strategy into the pretraining of WFM. In particular,
a theoretical framework has been proposed based on the inherent low-rank property of wireless channels. Within the framework, a rank condition has been derived to characterize whether a mask preserves sufficient channel information for reconstruction.
To enable LoRM, a Gumbel-Sigmoid operator has been introduced to generate a continuous soft mask in the forward pass. Besides, a normalized negative Log-Det loss has been employed as a differentiable surrogate for the rank-preservation condition.
Experimental results demonstrate that the proposed LoRM-WFM system effectively leverages low-rank structures to pretrain WFM.
Our work provides a novel perspective on WFM by incorporating low-rank modeling techniques.
Future research will further explore the application of WFM to diverse types of wireless data.

\bibliographystyle{IEEEtran}
\bibliography{citationnew}

\vfill

\end{document}